\documentclass[11pt,a4paper]{article}
\usepackage[T1]{fontenc}
\usepackage{lmodern}
\usepackage[margin=2.5cm]{geometry}
\usepackage{amsmath,amssymb}
\usepackage{graphicx}
\usepackage{bm}
\usepackage{array}
\usepackage[numbers,sort&compress]{natbib}
\usepackage[dvips,colorlinks=true,linkcolor=blue,citecolor=blue,urlcolor=blue]{hyperref}
\providecommand{\doi}[1]{\href{https://doi.org/#1}{doi:#1}}

\newcommand{\Mb}{M_b}

\title{\textbf{Baryon-number conservation pushes spontaneous scalarization toward first order}}
\author{Jose A. R. Cembranos\\[4pt]
\small Departamento de F\'{i}sica Te\'{o}rica and\\
\small Instituto de F\'{i}sica de Part\'{i}culas y del Cosmos (IPARCOS-UCM),\\
\small Facultad de Ciencias F\'{i}sicas, Universidad Complutense de Madrid, 28040 Madrid, Spain\\[2pt]
\small \href{mailto:cembra@ucm.es}{cembra@ucm.es}}
\date{}

\begin{document}
\maketitle

\begin{abstract}
Neutron stars in scalar-tensor gravity can develop a scalar field spontaneously. This phenomenon was described as a second-order phase transition, but recent computations find it often discontinuous. We show that this follows from baryon-number conservation. A first law of static stars fixes the coupling between the scalar field and the baryon content. Unlike in ordinary matter, where fixing a coupled density makes the transition more continuous, in self-gravitating stars fixing the baryon number pushes the transition toward first order, with tricritical points along realistic sequences.
\end{abstract}

\section{Introduction}\label{sec:intro}

Compact objects offer a unique opportunity to test gravity in the strong field regime. Pulsar timing and gravitational-wave observations are sensitive to new degrees of freedom that are hidden in the weak field limit, but that can be activated by the large compactness of neutron stars. The best known example is the spontaneous scalarization of neutron stars in the scalar--tensor theory of Damour and Esposito-Far\`ese (DEF)~\cite{Damour:1992we,Damour:1993hw}. In this theory, a star with a compactness above a critical value is unstable to the growth of the scalar field, and it evolves to a scalarized configuration~\cite{Damour:1993hw,Damour:1996ke,Harada:1997mr,Harada:1998ge,Novak:1997hw}. Binary pulsar observations have strongly constrained the parameter space of the massless theory~\cite{Freire:2012mg,Antoniadis:2013pzd,Zhao:2022vig}, but scalarization is still possible if the scalar field is massive~\cite{Ramazanoglu:2016kul}, and it can be induced dynamically in binary systems~\cite{Barausse:2012da,Palenzuela:2013hsa,Shibata:2013pra}.

For many years, spontaneous scalarization has been described as a second-order phase transition, in analogy with the spontaneous magnetization of a ferromagnet. The scalar charge $\alpha_A$ plays the role of the order parameter, while the coupling $\beta$ is the control parameter~\cite{Damour:1996ke}. However, recent works have shown that, at fixed baryon number, the transition is of first order in most of the parameter space, with metastable stars and discontinuous jumps~\cite{Unluturk:2025zie,Ozinan:2026bne,Staykov:2026ojk,Muniz:2025egq}. Ref.~\cite{Ozinan:2026bne} related it to the response of matter through a perturbative energy function, but it is not clear yet why first-order transitions are so common and where the continuous onset should be recovered. The question is not academic: a first-order transition implies metastable stars, hysteresis and a sudden release of binding energy, with possible observational consequences.

The main idea of this work is to realize that the answer is thermodynamic. In condensed matter physics, it is well known that the order of a transition can depend on whether a density coupled to the order parameter is fixed or can adjust freely. The quartic coefficient of the Landau expansion changes by a quantity whose sign is fixed by the susceptibility of that density. In ordinary matter, the susceptibility is positive, and the transition is more continuous when the density is fixed and can become of first order when it is free~\cite{Fisher:1968zzb,Larkin:1969,Blume:1971zza}. A neutron star is a system of this type, since its baryon number is conserved and the scalar field couples to it. However, self-gravitating stars have a negative susceptibility, analogous to the negative specific heat of self-gravitating systems~\cite{LyndenBell:1968yw,Thirring:1970,Padmanabhan:1989gm}, and the effect is reversed. In this work, we derive the first law of static scalar--tensor stars and we use the associated Maxwell relation to compute this coupling exactly. In this way, we obtain a simple formula for the difference between the Landau coefficient of a star that can exchange baryons and the one of a star with fixed baryon number, and the first law fixes its sign. This formula explains why first-order scalarization is so common and it predicts where it takes place. We have checked it with a median relative accuracy of $10^{-4}$ for eight nuclear equations of state (EOSs). More generally, our results show that a conservation law can act on a phase transition in self-gravitating matter in the opposite direction to that in ordinary matter, and that this effect can be analyzed with the standard tools of statistical mechanics.

\section{First law and ensembles}\label{sec:firstlaw}

We will work in the Einstein frame, where the action reads
\begin{equation}
S=\frac{1}{16\pi}\int\! d^4x\sqrt{-g}\,(R-2\partial\varphi\cdot\partial\varphi)+S_m[\psi_m,A^2(\varphi)g],
\end{equation}
with $\ln A=\beta\varphi^2/2$ in the DEF model. We assume that matter is a cold perfect fluid, with energy density $\tilde\varepsilon$, pressure $\tilde p$ and baryon density $\tilde n$ defined in the Jordan frame. We measure the baryon number by the baryon mass $\Mb=m_BN_b$, where $N_b$ is the number of baryons and $m_B$ the baryon rest mass. The static stars with vanishing scalar field at infinity constitute a two-parameter family, that can be labelled by $\Mb$ and $\beta$. The hydrostatic equilibrium implies that the injection energy per unit rest mass,
\begin{equation}
\mu=\tilde h\,A(\varphi)\,e^{\nu},\qquad \tilde h=\frac{\tilde\varepsilon+\tilde p}{m_B\tilde n},\label{eq:mu}
\end{equation}
is constant inside the star, where $e^{\nu}$ is the lapse function normalized at infinity. For GR stars, one has $\mu=\sqrt{1-2M/R}$, i.e. it only depends on the compactness. The ADM mass is stationary under variations of the matter at fixed baryon number~\cite{Bardeen:1970vja}, and $\beta$ only appears in the matter action $S_m$. Therefore, the mass satisfies
\begin{equation}
dM=\mu\,d\Mb+\Lambda\,d\beta,\qquad \Lambda=\frac12\int\! d^3x\sqrt{-g}\,A^4(\tilde\varepsilon-3\tilde p)\,\varphi^2 .\label{eq:firstlaw}
\end{equation}
The last term is given by the explicit derivative of the Lagrangian with respect to $\beta$, since $\partial_\beta(A^2g_{\mu\nu})=\varphi^2A^2g_{\mu\nu}$ is contracted with the energy-momentum tensor of the matter. $\Lambda$ vanishes for GR stars and it is positive for scalarized ones if $\tilde\varepsilon>3\tilde p$ in the entire star. This is the same condition that allows $\beta<0$ to produce the scalarization. As for conformally coupled fields in cosmology, the scalar is sourced by the trace of the energy-momentum tensor, and the contribution of relativistic matter is suppressed~\cite{Cembranos:2009ds}. If the star has a core with $\tilde\varepsilon<3\tilde p$, the sign of $\Lambda$ has to be checked.

Equation~\eqref{eq:firstlaw} defines two different ensembles. At fixed $\Mb$, the relevant potential is $M$, while at fixed $\mu$ it is $\Omega=M-\mu\Mb$, that verifies $d\Omega=-\Mb\,d\mu+\Lambda\,d\beta$ and the Maxwell relation
\begin{equation}
\left.\frac{\partial\Mb}{\partial\beta}\right|_\mu=-\left.\frac{\partial\Lambda}{\partial\mu}\right|_\beta .\label{eq:maxwell}
\end{equation}
A real star cannot exchange baryons, so it is described by the first ensemble. The second one corresponds to a star in contact with a reservoir of baryons, that fixes $\mu$, i.e. the redshift of the surface. For GR stars, $\mu=\sqrt{1-2M/R}$, so the second ensemble is equivalent to fix the compactness. This is the reason why the onset of scalarization is usually described in terms of the compactness, but it is not the physical ensemble.

\section{Landau coefficients}\label{sec:landau}

Near the threshold, the charge of the scalarized solutions verifies
\begin{equation}
\alpha_A^2=K_Q^2\,[\beta_c(Q)-\beta]+O(\alpha_A^4),\label{eq:landau}
\end{equation}
where $Q=\mu$ or $Q=\Mb$ is the quantity that is kept fixed, and $\beta_c(Q)$ is the threshold of the GR star with the same value of $Q$. This expansion is a consequence of the symmetry $\varphi\to-\varphi$. The scalarized branch bifurcates from the GR star at $\beta_c$ as a pitchfork: if $\epsilon$ is the amplitude of the zero mode, $\alpha_A$ is odd in $\epsilon$ while $\beta-\beta_c$ is even. By expanding the field equations up to third order, $\varphi=\epsilon f_1+\epsilon^3f_3$ and $\beta=\beta_c+\epsilon^2b_2$, the solvability condition of the equation for $f_3$ fixes $b_2$, and one obtains $K_Q^2=-\alpha_1^2/b_2$, where $\alpha_1$ is the charge of the zero mode. The metric and the fluid are perturbed at order $\epsilon^2$, and these perturbations depend on the quantity $Q$ that is kept fixed, so $K_Q$ also depends on it. For SLy at $1.4\,M_\odot$, this perturbative computation reproduces the numerical values of $1/K_Q^2$ within $10^{-3}$. The solvability condition is given in Appendix~\ref{app:details}. The quantity $1/K_Q^2$ is the quartic Landau coefficient in units of the quadratic one~\cite{Landau:1980mil}. If it is positive, the scalarized stars appear where the GR star becomes unstable ($\beta<\beta_c$), and the onset is continuous. On the contrary, if it is negative, they exist for $\beta>\beta_c$, they coexist with the stable GR star, and the onset is of first order~\cite{Unluturk:2025zie}. Near the threshold, one can write $\Lambda=\Lambda_1\alpha_A^2$, and the baryon number of the scalarized star at fixed $\mu$ as $\Mb=\Mb^{\rm GR}(\mu)+c_\mu\alpha_A^2$. By introducing Eq.~\eqref{eq:landau} in both sides of the Maxwell relation, we find
\begin{equation}
c_\mu=\Lambda_1\,\partial_\mu\beta_c ,\label{eq:cmu}
\end{equation}
where the derivatives are taken along the GR sequence. It means that the baryon content of the scalarized star is related to the slope of the threshold.

Let us fix now the baryon number to the one of the GR star with injection energy $\mu_0$. The scalarized star with the same $\Mb$ has $\mu=\mu_0+\delta\mu$, with $\delta\mu=-c_\mu\alpha_A^2/\partial_\mu\Mb$. In this way, Eq.~\eqref{eq:landau} at $\mu$ can be written as Eq.~\eqref{eq:landau} at $\mu_0$ with
\begin{equation}
\frac{1}{K_{\Mb}^2}=\frac{1}{K_\mu^2}-\frac{\Lambda_1\,(\partial_\mu\beta_c)^2}{|\partial_\mu\Mb|} .\label{eq:main}
\end{equation}
In this expression, we have taken into account that $\partial_\mu\Mb<0$ along the stable part of a GR sequence, since the baryon number increases while $\mu$ (the redshift factor of the surface) decreases. If $\Lambda_1>0$, the correction is never positive. This is the main result of this work: the conservation of the baryon number pushes the transition toward first order, and the size of this effect is fixed by the first law. Equation~\eqref{eq:main} has the same form as the relation between ensembles in condensed matter physics, but there the susceptibility $\partial_\mu\Mb$ is positive by thermodynamic stability, and fixing the density raises the quartic coefficient~\cite{Fisher:1968zzb,Larkin:1969}. The negative sign is a consequence of self-gravity, and it also makes the ensemble at fixed $\mu$ thermodynamically unstable, which is a further reason why it is not the physical one. The correction only vanishes for $\partial_\mu\beta_c=0$, i.e. for the star that is most easily scalarized in the sequence, and it is larger where the threshold depends strongly on the star, i.e. at both ends of the sequence. In fact, the transition at fixed $\Mb$ is of first order if and only if
\begin{equation}
\Lambda_1(\partial_\mu\beta_c)^2>|\partial_\mu\Mb|/K_\mu^2 .\label{eq:criterion}
\end{equation}
One can follow the same argument with the central pressure instead of $\mu$. It gives an identity that is useful from the numerical point of view (see Appendix~\ref{app:details}), but the central pressure is not a thermodynamic variable and the sign of the correction is not fixed in that case.

We have assumed that the shift $\delta\mu$ is small, which is not guaranteed close to the maximum mass, where $\partial_\mu\Mb\to0$ (see Appendix~\ref{app:details}).

\begin{figure}[tb]
\centering
\includegraphics[width=0.55\textwidth]{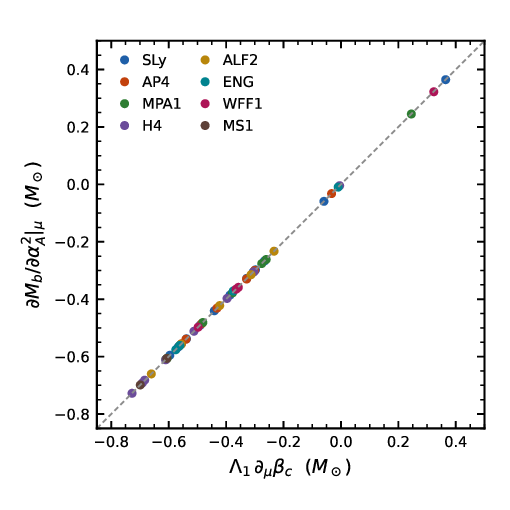}
\caption{Check of the Maxwell relation~\eqref{eq:cmu} for $59$ GR stars of eight EOSs. Vertical axis: variation of the baryon mass per unit $\alpha_A^2$ at fixed injection energy, computed from scalarized stars. Horizontal axis: $\Lambda_1\partial_\mu\beta_c$, where $\Lambda$ is given by the integral of Eq.~\eqref{eq:firstlaw} and $\beta_c$ is computed along the GR sequence. The dashed line corresponds to the equality.}
\label{fig:maxwell}
\end{figure}

\section{Numerical test}\label{sec:numerics}

We have solved the static field equations~\cite{Damour:1993hw} for eight nuclear EOSs (SLy, AP4, MPA1, H4, ALF2, ENG, WFF1 and MS1), by using the piecewise-polytropic parametrization of Ref.~\cite{Read:2008iy} with the SLy crust~\cite{Douchin:2001sv}, and for $59$ GR stars with masses between $0.4$ and $2.2\,M_\odot$ and $0.045\le M/R\le0.265$ (Table~\ref{tab:stars}). For each star, we have computed the threshold $\beta_c$ from the static zero mode, and the scalarized stars at $\beta_c-\beta=0.0025$, $0.005$ and $0.01$, with $\mu$ given by Eq.~\eqref{eq:mu} and $\Lambda$ by Eq.~\eqref{eq:firstlaw}. The quantities per unit $\alpha_A^2$ are extrapolated to zero amplitude.

\begin{figure}[tb]
\centering
\includegraphics[width=0.55\textwidth]{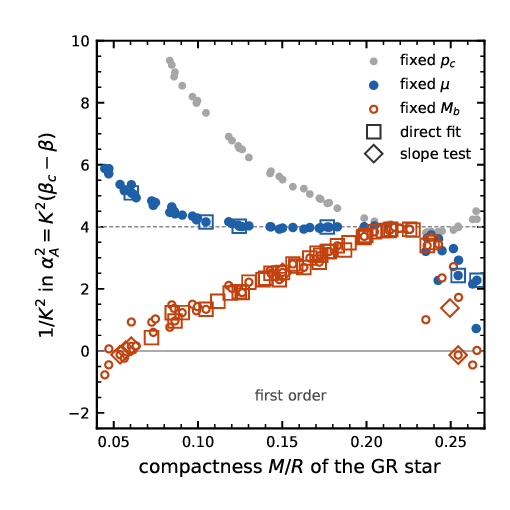}
\caption{Landau coefficient $1/K^2$ of Eq.~\eqref{eq:landau} for the $59$ stars: at fixed injection energy (filled circles), at fixed baryon number (open circles) and, for comparison, at fixed central pressure (grey; values above $10$ at low compactness are not shown). The circles are obtained from the fits at fixed central pressure, Eq.~\eqref{eq:pc} and Eq.~\eqref{eq:main}. Squares: independent direct fits with scalarized stars of the same injection energy (blue) or the same baryon number (orange; it includes some additional stars). Diamonds: slope test at fixed baryon number for SLy (see Appendix~\ref{app:details}). Negative values correspond to a first-order onset. The dashed line marks $1/K^2=4$ ($K=1/2$).}
\label{fig:ensembles}
\end{figure}

All the ingredients have been checked (see Appendix~\ref{app:details}). In particular, the Maxwell relation~\eqref{eq:cmu} is satisfied with a median relative residual of $1.3\times10^{-4}$ (Fig.~\ref{fig:maxwell}), so Eq.~\eqref{eq:main} follows just from the definitions. The values of $K_\mu$ and $K_{\Mb}$ given by Eq.~\eqref{eq:main} agree with direct fits at fixed $\mu$ and at fixed $\Mb$, and with the slope of the scalarized branch~\cite{Unluturk:2025zie} (squares and diamonds in Fig.~\ref{fig:ensembles}). $\Lambda_1$ is positive for the $59$ stars, and the expansion is valid in the range of our fits.

\section{Results}\label{sec:results}

Figure~\ref{fig:ensembles} shows the coefficients in both ensembles. At fixed injection energy, $1/K_\mu^2$ is positive for all the computed stars, with a minimum value of $0.72$ near the maximum mass. It means that, in the grand-canonical ensemble, the scalarization is continuous for all the analyzed nuclear EOSs. This is not a general property, since we have found negative values for incompressible stars with $M/R\gtrsim0.34$. It is particularly interesting that $K_\mu$ is almost universal. For $0.12\le M/R\le0.23$, it is equal to $0.501$ within $1.3\%$ for the eight EOSs, so $\alpha_A\simeq\tfrac12\sqrt{\beta_c-\beta}$. It decreases to $0.41$ at $M/R\approx0.05$ and it increases near the maximum mass. At the maximum of $\beta_c$, where the three coefficients coincide, we find $K=0.50\pm0.01$ for the eight nuclear EOSs, and also for polytropes and incompressible stars. In the perturbative computation, this value is the result of a compensation between the self-interaction of the scalar field and the response of the fluid, but we have not found a reason for it to be exact. Since at this point $K$ is also the physical coefficient at fixed baryon number, the most easily scalarized star of a sequence has $\alpha_A\simeq\tfrac12(\beta_c^{\max}-\beta)^{1/2}$, almost independently of the EOS. The value of the threshold, $\beta_c^{\max}\simeq-4.35$, is known to be nearly independent of the EOS~\cite{Damour:1993hw,Harada:1998ge}; the new result is the amplitude $K\simeq1/2$. Other universal relations for scalarized neutron stars have been found in Refs.~\cite{Pappas:2018csu,Yagi:2021loe}. If the baryon number is fixed, $1/K^2$ is reduced in all the cases except at the maximum of $\beta_c$ (near $M/R\approx0.22$), where both coefficients are equal as required by Eq.~\eqref{eq:main}. The correction grows at low compactness, where the threshold is steeper, and near the maximum mass, where $|\partial_\mu\Mb|$ decreases. For the four sequences that we have followed up to both ends (SLy, AP4, MPA1 and H4), the correction is larger than $1/K_\mu^2$ at both of them, and the onset is of first order there. In the intermediate region, the transition is still continuous.

\begin{figure}[tb]
\centering
\includegraphics[width=0.55\textwidth]{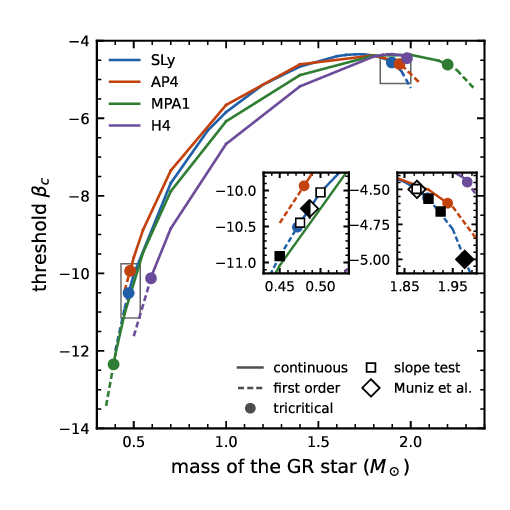}
\caption{Order of the onset of scalarization at fixed baryon number along the GR sequences of four EOSs: threshold $\beta_c$ as function of the mass of the GR star. The line is solid where the onset is continuous and dashed where Eq.~\eqref{eq:criterion} makes it of first order. The dots are the tricritical points. The insets zoom on the regions marked by the grey boxes. Squares: slope test for SLy stars at fixed baryon number. Diamonds: results of Ref.~\cite{Muniz:2025egq} for an SLy-type EOS, placed on the SLy curve at their value of $\beta$. Open (filled) markers correspond to a continuous (first-order) onset, and the half-filled one to the boundary of the low-mass first-order region.}
\label{fig:phase}
\end{figure}

Figure~\ref{fig:phase} shows the corresponding phase diagram. Each of these four sequences presents two tricritical points (see Appendix~\ref{app:details}), where Eq.~\eqref{eq:criterion} becomes an equality: at $M\simeq0.4$--$0.6\,M_\odot$ and $\beta\simeq-10$ to $-12.3$, and at $M\simeq1.9$--$2.2\,M_\odot$ and $\beta\simeq-4.45$ to $-4.61$. For SLy, they are located at $(0.47\,M_\odot,-10.5)$ and $(1.90\,M_\odot,-4.56)$. At these points, the quartic coefficient vanishes and the sextic one determines the onset. Mean-field theory then predicts the tricritical law $\alpha_A\propto(\beta_c-\beta)^{1/4}$, instead of the exponent $1/2$. We have checked it with scalarized stars that have the baryon number of the SLy tricritical points (see Appendix~\ref{app:details}). Both exponents are universal, since they only depend on the symmetry $\varphi\to-\varphi$, while the amplitudes, as $K$, are only quasi-universal. For $-4.56<\beta<-4.35$, both bifurcations of the SLy sequence are continuous. For $-10.5<\beta<-4.56$, the low-mass one is continuous and the high-mass one is of first order. Below $-10.5$, both are of first order. These values are in agreement with direct computations at fixed baryon number. Muniz \textit{et al.} found that the high-mass bifurcation of an SLy-type EOS is continuous for $\beta=-4.5$ and of first order for $\beta=-5$, and that the low-mass one is of first order for $\beta\lesssim-10.25$~\cite{Muniz:2025egq} (diamonds in Fig.~\ref{fig:phase}). Our slope test, that does not use Eq.~\eqref{eq:main}, confirms the order of the onset on both sides of the two SLy tricritical points (squares in Fig.~\ref{fig:phase}). In the energy function of Ref.~\cite{Ozinan:2026bne}, the destabilizing contribution is originated by the rearrangement of matter at fixed baryon number. Eq.~\eqref{eq:main} identifies its thermodynamic content and fixes its sign.

\section{Conclusions}\label{sec:conclusions}

We have shown that spontaneous scalarization is a phase transition with a conserved charge. In the ensemble where the baryon number can change, i.e. at fixed injection energy, the onset is continuous for all the computed nuclear EOSs, and the Landau coefficient is almost universal. However, a real star has a fixed baryon number, and this constraint reduces the quartic coefficient by the non-negative quantity given by Eq.~\eqref{eq:main}, which is determined by the first law and by the slope of the threshold along the GR sequence. The mechanism is the same that relates the ensembles in condensed matter systems coupled to a density~\cite{Fisher:1968zzb,Larkin:1969,Blume:1971zza}, but its effect is reversed by the negative susceptibility of self-gravitating stars. The criterion~\eqref{eq:criterion} only requires static stars at the threshold and their scalarized neighbours, without following the branches.

The derivation does not depend on the particular DEF coupling, but only on the symmetry $\varphi\to-\varphi$. For any symmetric coupling $A(\varphi;\lambda)$ with a parameter $\lambda$, Eq.~\eqref{eq:firstlaw} holds with $\Lambda=-\int\!\sqrt{-g}\,T\,\partial_\lambda\ln A$, and Eq.~\eqref{eq:main} follows with the same sign if $\Lambda_1>0$. A mass term for the scalar field introduces a new term in the action that does not involve the matter, so $\mu$ and the Maxwell relation do not change. In all these cases, the conservation of the baryon number pushes the onset toward first order at the ends of a sequence, while it can remain continuous close to the most easily scalarized star if $1/K_\mu^2>0$ there.

The canonical ensemble is the physical one for isolated stars, since their baryon number only changes slowly, by accretion or mass loss. A star accreting at fixed $\beta$ moves along its sequence with fixed composition. If the onset is of first order, it remains in the metastable GR branch beyond the threshold, and the scalarization takes place through a jump that releases binding energy, with hysteresis in the opposite direction~\cite{Unluturk:2025zie,Staykov:2026ojk}. At fixed baryon number, $M$ is the energy of the configurations accessible to the star, so the Landau order coincides with the dynamical one. In fact, by the turning-point argument for stars at fixed $\Mb$~\cite{Harada:1998ge}, if $1/K_{\Mb}^2<0$, the small-amplitude scalarized branch is unstable and it joins the stable one at a fold in $\Mb$. In mergers, the baryon number of each star is also fixed on the dynamical time scale~\cite{Barausse:2012da,Palenzuela:2013hsa,Shibata:2013pra}. The dynamical evolution of these configurations can be studied with a hydrodynamical Misner-Sharp formulation of the gravitational collapse in scalar-tensor theories~\cite{Cembranos:2025ovr}. Consequences for binary pulsars, accreting systems and mergers deserve further investigations.

\section*{Acknowledgments}

{\sloppy This research was supported by the project PID2022-139841NB-I00 and project PID2025-169600NB-C21 of MICIU/AEI/10.13039/501100011033 and FEDER, UE. This work is also part of the COST (European Cooperation in Science and Technology) Actions CA21106, CA21136, CA22113 and CA23130. The author acknowledges the use of generative AI tools during the preparation of this work, and takes full responsibility for its content.\par}

\appendix
\begingroup
\section{Technical details}\label{app:details}
\setcounter{equation}{0}
\renewcommand{\theequation}{A\arabic{equation}}
\renewcommand{\theHequation}{A\arabic{equation}}
\setcounter{table}{0}
\renewcommand{\thetable}{A\arabic{table}}
\renewcommand{\theHtable}{A\arabic{table}}

\subsection{Numerical method}

We have integrated the static equations of the DEF model in the Einstein frame~\cite{Damour:1993hw} for a cold perfect fluid, with the metric $ds^2=-e^{2\nu}dt^2+(1-2m/r)^{-1}dr^2+r^2d\Omega^2$:
\begin{equation}
\begin{aligned}
m'&=4\pi r^2A^4\tilde\varepsilon+\tfrac12 r(r-2m)\psi^2,\\
\nu'&=\frac{m+4\pi r^3A^4\tilde p}{r(r-2m)}+\tfrac12 r\psi^2,\\
\tilde p'&=-(\tilde\varepsilon+\tilde p)(\nu'+\beta\varphi\psi),\qquad \varphi'=\psi,\\
\psi'&=\frac{4\pi rA^4\bigl[\beta\varphi(\tilde\varepsilon-3\tilde p)+r\psi(\tilde\varepsilon-\tilde p)\bigr]}{r-2m}-\frac{2(r-m)\psi}{r(r-2m)},\\
\Mb'&=\frac{4\pi r^2A^3m_B\tilde n}{\sqrt{1-2m/r}},
\end{aligned}\label{eq:static}
\end{equation}
We start the integration with a series expansion at $r=10^{-5}$ and we finish it at the surface, defined by $\tilde p=10^{-12}p_c$, with a relative tolerance of $10^{-10}$--$10^{-11}$. The solution is matched to the Just exterior, that provides $M$, $\alpha_A$, $\varphi_\infty$ and the lapse at the surface. The central value of the scalar field is fixed by the condition $\varphi_\infty=0$. For the EOSs, we use the piecewise polytropes of Ref.~\cite{Read:2008iy} with the SLy crust~\cite{Douchin:2001sv}. The $59$ GR stars are listed in Table~\ref{tab:stars}. The threshold $\beta_c$ is the largest value of $\beta$ for which the linear scalar perturbation of the GR star is regular with $\varphi_\infty=0$, and it is computed with a precision of $10^{-6}$. $\mu$ is evaluated at the surface, with the lapse normalized at infinity, and $\Lambda$ is integrated together with the interior solution and rescaled by the lapse at the surface. For each GR star, we compute the scalarized stars at fixed central pressure for $\beta_c-\beta=0.0025$, $0.005$ and $0.01$. The variations per unit $\alpha_A^2$ of $\Mb$, $\mu$ and $\Lambda$ ($c_2$, $\mu_1$ and $\Lambda_1$, respectively) are extrapolated linearly to zero amplitude. The derivatives along the GR sequence are computed by central differences with a step of $0.2\%$ in $p_c$.

\begin{table}[!htb]
\caption{GR stars of the numerical test: masses (in $M_\odot$) and range of compactness for each EOS.}
\label{tab:stars}
\centering
\begin{tabular}{lc>{\raggedright\arraybackslash}p{0.55\textwidth}}
\hline\hline
EOS & $M/R$ & $M/M_\odot$\\
\hline
SLy & $0.047$--$0.265$ & $0.4$, $0.45$, $0.5$, $0.6$, $0.7$, $0.8$, $1.0$, $1.2$, $1.4$, $1.6$, $1.7$, $1.8$, $1.85$, $1.9$, $1.95$\\
AP4 & $0.056$--$0.263$ & $0.45$, $0.5$, $0.7$, $1.0$, $1.2$, $1.4$, $1.7$, $1.9$, $1.95$\\
MPA1 & $0.047$--$0.265$ & $0.4$, $0.6$, $0.8$, $1.0$, $1.2$, $1.4$, $1.8$, $2.0$, $2.1$, $2.2$\\
H4 & $0.045$--$0.242$ & $0.45$, $0.6$, $0.8$, $1.0$, $1.2$, $1.4$, $1.6$, $1.9$, $1.98$, $2.0$\\
ALF2 & $0.060$--$0.214$ & $0.5$, $0.7$, $1.0$, $1.4$, $1.8$\\
ENG & $0.075$--$0.226$ & $0.6$, $1.0$, $1.4$, $1.8$\\
WFF1 & $0.086$--$0.243$ & $0.6$, $1.0$, $1.4$, $1.7$\\
MS1 & $0.100$--$0.178$ & $1.0$, $1.8$\\
\hline\hline
\end{tabular}
\end{table}

\subsection{Perturbative computation}

On the GR star at threshold, the zero mode satisfies $(wf_1')'=wVf_1$, with $w=r^2e^{\nu}\sqrt{1-2m/r}$ and $V=4\pi r\beta_c(\tilde\varepsilon-3\tilde p)/(r-2m)$, as follows from Eq.~\eqref{eq:static} with the GR equations for $m$ and $\nu$. The operator is self-adjoint with this weight, and we normalize $f_1(0)=1$. At third order, $(wf_3')'-wVf_3=w(b_2N+S)$, with $N=4\pi r(\tilde\varepsilon-3\tilde p)f_1/(r-2m)$, where $S$ contains the products of $f_1$ with the second-order perturbations of $A^4$, of the metric and of the fluid. By multiplying by $f_1$ and integrating, the left-hand side vanishes and
\begin{equation}
b_2=-\frac{\int_0^\infty wf_1S\,dr}{\int_0^\infty wf_1N\,dr}.
\end{equation}
At second order, the response of the fluid follows from the constancy of $\mu$: $\tilde p_2=(\tilde\varepsilon+\tilde p)(\chi-\beta_cf_1^2/2)$, with $\chi=\mu_2/\mu-\nu_2$. The free constant $\chi(0)$ is fixed by the ensemble, through $\tilde p_2(0)=0$, $\mu_2=0$ or $M_{b2}=0$, and this is the only way in which $K_Q$ depends on $Q$. For SLy at $1.4\,M_\odot$, we find $1/K_Q^2=4.760$, $3.995$ and $3.204$ at fixed $p_c$, $\mu$ and $\Mb$, to be compared with the numerical values $4.759$, $3.994$ and $3.203$.

\subsection{Maxwell relation}

By defining $\partial=d/d\ln p_c$ along the GR sequence, the Maxwell relation can be written as
\begin{equation}
\partial\mu\;c_2-\mu_1\,\partial\Mb-\Lambda_1\,\partial\beta_c=0,
\end{equation}
and it is satisfied with a median relative residual of $1.3\times10^{-4}$ and a maximum one of $3\times10^{-3}$. It leads to Eq.~\eqref{eq:cmu} by using $c_\mu=c_2-\partial\Mb\,\mu_1/\partial\mu$ (see Fig.~\ref{fig:maxwell}).

\subsection{Fixed central pressure}

If we repeat the argument that leads to Eq.~\eqref{eq:main} with $p_c$ instead of $\mu$, we find
\begin{equation}
\frac{1}{K_{\Mb}^2}=\frac{1}{K_{p_c}^2}+\frac{\partial\beta_c\;c_2}{\partial\Mb},\label{eq:pc}
\end{equation}
This expression is equivalent to Eq.~\eqref{eq:main} through the Maxwell relation, but the sign of the correction is not fixed. The direct fits at fixed baryon number reproduce it within $10^{-3}$ when they converge ($40$ stars between $0.7$ and $2.0\,M_\odot$, some of them not included in Table~\ref{tab:stars}; squares in Fig.~\ref{fig:ensembles}). Near a change of sign of $1/K_{\Mb}^2$, the direct fit is affected by the quartic term, and we use the slope test. At fixed $\beta=\beta_c(p_b)$, the ratio $S$ between $d\Mb/dp_c$ on the scalarized branch and on the GR sequence tends to $K_{p_c}^2/K_{\Mb}^2$ at the bifurcation point, and $S<0$ is the criterion of Ref.~\cite{Unluturk:2025zie} for a first-order transition. Table~\ref{tab:A1} shows that $S$ converges to the prediction, also for the stars where the onset is of first order ($0.45$, $1.9$ and $1.925\,M_\odot$). The direct fits at fixed injection energy, for six stars between $0.5$ and $2.2\,M_\odot$, agree with Eq.~\eqref{eq:main} within $10^{-3}$.

\begin{table}[!htb]
\caption{Slope test for SLy, computed between the bifurcation point and $p_c=p_b(1\pm\epsilon)$. The last column is $K_{p_c}^2/K_{\Mb}^2$ given by Eq.~\eqref{eq:pc}.}
\label{tab:A1}
\centering
\begin{tabular}{cccccc}
\hline\hline
$M/M_\odot$ & $\epsilon=0.001$ & $0.002$ & $0.004$ & $0.008$ & Eq.~(\ref{eq:pc})\\
\hline
$0.45$ & $-0.0093$ & $-0.0092$ & $-0.0091$ & $-0.0088$ & $-0.0094$\\
$0.475$ & $0.0016$ & $0.0016$ & $0.0018$ & $0.0020$ & $0.0015$\\
$0.5$ & $0.0125$ & $0.0126$ & $0.0127$ & $0.0130$ & $0.0125$\\
$1.2$ & $0.4586$ & $0.4589$ & $0.4594$ & $0.4605$ & $0.4583$\\
$1.875$ & $0.355$ & $0.358$ & $0.364$ & $0.375$ & $0.353$\\
$1.9$ & $-0.030$ & $-0.026$ & $-0.019$ & $-0.004$ & $-0.034$\\
$1.925$ & $-0.607$ & $-0.602$ & $-0.592$ & $-0.573$ & $-0.611$\\
\hline\hline
\end{tabular}
\end{table}

\subsection{Tricritical points}

Table~\ref{tab:A2} shows the points where $1/K_{\Mb}^2$ changes its sign along the four sequences that we have followed up to both ends. They are obtained by linear interpolation between the computed stars, with steps in mass of $0.025$--$0.1\,M_\odot$.

\begin{table}[!htb]
\caption{Tricritical points at fixed baryon number.}
\label{tab:A2}
\centering
\begin{tabular}{ccccccc}
\hline\hline
 & \multicolumn{3}{c}{low mass} & \multicolumn{3}{c}{high mass}\\
EOS & $M/M_\odot$ & $M/R$ & $\beta_c$ & $M/M_\odot$ & $M/R$ & $\beta_c$\\
\hline
SLy & $0.47$ & $0.057$ & $-10.5$ & $1.90$ & $0.254$ & $-4.56$ \\
AP4 & $0.48$ & $0.060$ & $-9.9$ & $1.94$ & $0.261$ & $-4.60$ \\
MPA1 & $0.39$ & $0.046$ & $-12.3$ & $2.20$ & $0.266$ & $-4.61$ \\
H4 & $0.59$ & $0.061$ & $-10.1$ & $1.98$ & $0.236$ & $-4.45$ \\
\hline\hline
\end{tabular}
\end{table}

\subsection{Tricritical exponent}

For the baryon numbers of the two SLy tricritical points, $\Mb=0.4831\,M_\odot$ and $2.2049\,M_\odot$, we have computed scalarized stars at fixed $\Mb$ for $\beta_c-\beta$ between $10^{-6}$ and $10^{-3}$. At low mass, the local exponent $d\ln\alpha_A/d\ln(\beta_c-\beta)$ decreases from $0.28$ to $0.254$, with $\beta_c-\beta\simeq2\,\alpha_A^4$. At high mass, it decreases from $0.35$ to $0.27$, with $\beta_c-\beta\simeq62\,\alpha_A^4$ and a small quadratic term due to the finite precision in the location of the tricritical point. The sextic coefficient is positive in both cases, so they are standard tricritical points.

\subsection{Sign of $\Lambda_1$ and validity}

We find $\Lambda_1>0$ for the $59$ stars, with values from $0.0015$ to $0.12\,M_\odot$. This includes the three heaviest ones, whose central ratio $\tilde p_c/\tilde\varepsilon_c$ is slightly larger than $1/3$. At the maximum mass, the central ratio is $0.29$--$0.81$, so the sign of $\Lambda_1$ must be checked for the heaviest stars of stiff EOSs. The expansion that leads to Eq.~\eqref{eq:main} requires $|\delta\mu|\ll\mu-\mu_{\rm turn}$, where $\mu_{\rm turn}$ is the injection energy at the turning point of the GR sequence, i.e. $|\alpha_A|\ll\alpha_v$, with
\begin{equation}
\alpha_v^2=\frac{|\partial_\mu\Mb|\,(\mu-\mu_{\rm turn})}{|c_\mu|}.
\end{equation}
Close to the high-mass tricritical points, which are below the maximum mass in all the cases, we find $\alpha_v\ge0.16$, while our fits use $|\alpha_A|\le0.1$. Far from the maximum mass, $\alpha_v$ is of order unity or larger.

\endgroup

\bibliographystyle{unsrtnat-eprint}
\bibliography{refs}

\begin{thebibliography}{31}
\providecommand{\natexlab}[1]{#1}
\providecommand{\url}[1]{\texttt{#1}}
\expandafter\ifx\csname urlstyle\endcsname\relax
  \providecommand{\doi}[1]{doi: #1}\else
  \providecommand{\doi}{doi: \begingroup \urlstyle{rm}\Url}\fi

\bibitem[Damour and Esposito-Farese(1992)]{Damour:1992we}
Thibault Damour and Gilles Esposito-Farese.
\newblock {Tensor multiscalar theories of gravitation}.
\newblock \emph{Class. Quant. Grav.}, 9:\penalty0 2093--2176, 1992.
\newblock \doi{10.1088/0264-9381/9/9/015}.

\bibitem[Damour and Esposito-Farese(1993)]{Damour:1993hw}
Thibault Damour and Gilles Esposito-Farese.
\newblock {Nonperturbative strong field effects in tensor - scalar theories of
  gravitation}.
\newblock \emph{Phys. Rev. Lett.}, 70:\penalty0 2220--2223, 1993.
\newblock \doi{10.1103/PhysRevLett.70.2220}.

\bibitem[Damour and Esposito-Farese(1996)]{Damour:1996ke}
Thibault Damour and Gilles Esposito-Farese.
\newblock {Tensor - scalar gravity and binary pulsar experiments}.
\newblock \emph{Phys. Rev. D}, 54:\penalty0 1474--1491, 1996.
\newblock \doi{10.1103/PhysRevD.54.1474}.
\newblock \href{https://arxiv.org/abs/gr-qc/9602056}{arXiv:gr-qc/9602056}.

\bibitem[Harada(1997)]{Harada:1997mr}
Tomohiro Harada.
\newblock {Stability analysis of spherically symmetric star in scalar - tensor
  theories of gravity}.
\newblock \emph{Prog. Theor. Phys.}, 98:\penalty0 359--379, 1997.
\newblock \doi{10.1143/PTP.98.359}.
\newblock \href{https://arxiv.org/abs/gr-qc/9706014}{arXiv:gr-qc/9706014}.

\bibitem[Harada(1998)]{Harada:1998ge}
Tomohiro Harada.
\newblock {Neutron stars in scalar tensor theories of gravity and catastrophe
  theory}.
\newblock \emph{Phys. Rev. D}, 57:\penalty0 4802--4811, 1998.
\newblock \doi{10.1103/PhysRevD.57.4802}.
\newblock \href{https://arxiv.org/abs/gr-qc/9801049}{arXiv:gr-qc/9801049}.

\bibitem[Novak(1998)]{Novak:1997hw}
Jerome Novak.
\newblock {Spherical neutron star collapse in tensor - scalar theory of
  gravity}.
\newblock \emph{Phys. Rev. D}, 57:\penalty0 4789--4801, 1998.
\newblock \doi{10.1103/PhysRevD.57.4789}.
\newblock \href{https://arxiv.org/abs/gr-qc/9707041}{arXiv:gr-qc/9707041}.

\bibitem[Freire et~al.(2012)Freire, Wex, Esposito-Farese, Verbiest, Bailes,
  Jacoby, Kramer, Stairs, Antoniadis, and Janssen]{Freire:2012mg}
Paulo C.~C. Freire, Norbert Wex, Gilles Esposito-Farese, Joris P.~W. Verbiest,
  Matthew Bailes, Bryan~A. Jacoby, Michael Kramer, Ingrid~H. Stairs, John
  Antoniadis, and Gemma~H. Janssen.
\newblock {The relativistic pulsar-white dwarf binary PSR J1738+0333 II. The
  most stringent test of scalar-tensor gravity}.
\newblock \emph{Mon. Not. Roy. Astron. Soc.}, 423:\penalty0 3328, 2012.
\newblock \doi{10.1111/j.1365-2966.2012.21253.x}.
\newblock \href{https://arxiv.org/abs/1205.1450}{arXiv:1205.1450}.

\bibitem[Antoniadis et~al.(2013)]{Antoniadis:2013pzd}
John Antoniadis et~al.
\newblock {A Massive Pulsar in a Compact Relativistic Binary}.
\newblock \emph{Science}, 340:\penalty0 6131, 2013.
\newblock \doi{10.1126/science.1233232}.
\newblock \href{https://arxiv.org/abs/1304.6875}{arXiv:1304.6875}.

\bibitem[Zhao et~al.(2022)Zhao, Freire, Kramer, Shao, and Wex]{Zhao:2022vig}
Junjie Zhao, Paulo C.~C. Freire, Michael Kramer, Lijing Shao, and Norbert Wex.
\newblock {Closing a spontaneous-scalarization window with binary pulsars}.
\newblock \emph{Class. Quant. Grav.}, 39\penalty0 (11):\penalty0 11LT01, 2022.
\newblock \doi{10.1088/1361-6382/ac69a3}.
\newblock \href{https://arxiv.org/abs/2201.03771}{arXiv:2201.03771}.

\bibitem[Ramazano{\u{g}}lu and Pretorius(2016)]{Ramazanoglu:2016kul}
Fethi~M. Ramazano{\u{g}}lu and Frans Pretorius.
\newblock {Spontaneous Scalarization with Massive Fields}.
\newblock \emph{Phys. Rev. D}, 93\penalty0 (6):\penalty0 064005, 2016.
\newblock \doi{10.1103/PhysRevD.93.064005}.
\newblock \href{https://arxiv.org/abs/1601.07475}{arXiv:1601.07475}.

\bibitem[Barausse et~al.(2013)Barausse, Palenzuela, Ponce, and
  Lehner]{Barausse:2012da}
Enrico Barausse, Carlos Palenzuela, Marcelo Ponce, and Luis Lehner.
\newblock {Neutron-star mergers in scalar-tensor theories of gravity}.
\newblock \emph{Phys. Rev. D}, 87:\penalty0 081506, 2013.
\newblock \doi{10.1103/PhysRevD.87.081506}.
\newblock \href{https://arxiv.org/abs/1212.5053}{arXiv:1212.5053}.

\bibitem[Palenzuela et~al.(2014)Palenzuela, Barausse, Ponce, and
  Lehner]{Palenzuela:2013hsa}
Carlos Palenzuela, Enrico Barausse, Marcelo Ponce, and Luis Lehner.
\newblock {Dynamical scalarization of neutron stars in scalar-tensor gravity
  theories}.
\newblock \emph{Phys. Rev. D}, 89\penalty0 (4):\penalty0 044024, 2014.
\newblock \doi{10.1103/PhysRevD.89.044024}.
\newblock \href{https://arxiv.org/abs/1310.4481}{arXiv:1310.4481}.

\bibitem[Shibata et~al.(2014)Shibata, Taniguchi, Okawa, and
  Buonanno]{Shibata:2013pra}
Masaru Shibata, Keisuke Taniguchi, Hirotada Okawa, and Alessandra Buonanno.
\newblock {Coalescence of binary neutron stars in a scalar-tensor theory of
  gravity}.
\newblock \emph{Phys. Rev. D}, 89\penalty0 (8):\penalty0 084005, 2014.
\newblock \doi{10.1103/PhysRevD.89.084005}.
\newblock \href{https://arxiv.org/abs/1310.0627}{arXiv:1310.0627}.

\bibitem[{\"U}nl{\"u}t{\"u}rk et~al.(2025){\"U}nl{\"u}t{\"u}rk, Tuna, Yamak,
  and Ramazano{\u{g}}lu]{Unluturk:2025zie}
K{\i}van{\c{c}}~{\.I}. {\"U}nl{\"u}t{\"u}rk, Semih Tuna, O{\u{g}}uzhan~K.
  Yamak, and Fethi~M. Ramazano{\u{g}}lu.
\newblock {Nature of Phase Transitions and Metastability in Scalar-Tensor
  Theories}.
\newblock \emph{Phys. Rev. Lett.}, 135\penalty0 (6):\penalty0 061401, 2025.
\newblock \doi{10.1103/14xz-d7xf}.
\newblock \href{https://arxiv.org/abs/2502.01781}{arXiv:2502.01781}.

\bibitem[{\"O}zinan et~al.(2026){\"O}zinan, {\"U}nl{\"u}t{\"u}rk, and
  Ramazano{\u{g}}lu]{Ozinan:2026bne}
Murat {\"O}zinan, K{\i}van{\c{c}}~{\.I}. {\"U}nl{\"u}t{\"u}rk, and Fethi~M.
  Ramazano{\u{g}}lu.
\newblock {Underlying mechanisms of phase transitions in scalar-tensor
  theories}.
\newblock \emph{Phys. Rev. D}, 114\penalty0 (2):\penalty0 024054, 2026.
\newblock \doi{10.1103/1brh-qzls}.
\newblock \href{https://arxiv.org/abs/2604.24867}{arXiv:2604.24867}.

\bibitem[Staykov et~al.(2026)Staykov, Ramazano{\u{g}}lu, Doneva, and
  Yazadjiev]{Staykov:2026ojk}
Kalin~V. Staykov, Fethi~M. Ramazano{\u{g}}lu, Daniela~D. Doneva, and
  Stoytcho~S. Yazadjiev.
\newblock {Phase transition structure of scalarized neutron stars: The effect
  of rotation and linear coupling}.
\newblock \emph{Phys. Rev. D}, 114\penalty0 (2):\penalty0 024082, 2026.
\newblock \doi{10.1103/8ht3-r4nb}.
\newblock \href{https://arxiv.org/abs/2604.21298}{arXiv:2604.21298}.

\bibitem[Muniz et~al.(2025)Muniz, Ortiz, and Mendes]{Muniz:2025egq}
Jo{\~a}o Vitor~M. Muniz, N{\'e}stor Ortiz, and Raissa F.~P. Mendes.
\newblock {Phase transition mechanism of spontaneous scalarization}.
\newblock \emph{Phys. Rev. D}, 112\penalty0 (6):\penalty0 064037, 2025.
\newblock \doi{10.1103/qh47-qv76}.
\newblock \href{https://arxiv.org/abs/2503.11385}{arXiv:2503.11385}.

\bibitem[Fisher(1968)]{Fisher:1968zzb}
Michael~E. Fisher.
\newblock {Renormalization of Critical Exponents by Hidden Variables}.
\newblock \emph{Phys. Rev.}, 176:\penalty0 257--272, 1968.
\newblock \doi{10.1103/PhysRev.176.257}.

\bibitem[Larkin and Pikin(1969)]{Larkin:1969}
A.~I. Larkin and S.~A. Pikin.
\newblock {Phase Transitions of the First Order but Nearly of the Second}.
\newblock \emph{Sov. Phys. JETP}, 29\penalty0 (5):\penalty0 891, 1969.
\newblock [Zh. Eksp. Teor. Fiz. {\bf 56}, 1664 (1969)].

\bibitem[Blume et~al.(1971)Blume, Emery, and Griffiths]{Blume:1971zza}
M.~Blume, V.~J. Emery, and Robert~B. Griffiths.
\newblock {Ising Model for the lamda Transition and Phase Separation in He-3-
  He-4 Mixtures}.
\newblock \emph{Phys. Rev. A}, 4:\penalty0 1071--1077, 1971.
\newblock \doi{10.1103/PhysRevA.4.1071}.

\bibitem[Lynden-Bell and Wood(1968)]{LyndenBell:1968yw}
D.~Lynden-Bell and Roger Wood.
\newblock {The gravo-thermal catastrophe in isothermal spheres and the onset of
  red-giant structure for stellar systems}.
\newblock \emph{Mon. Not. Roy. Astron. Soc.}, 138:\penalty0 495--525, 1968.
\newblock \doi{10.1093/mnras/138.4.495}.

\bibitem[Thirring(1970)]{Thirring:1970}
Walter Thirring.
\newblock {Systems with negative specific heat}.
\newblock \emph{Z. Phys.}, 235:\penalty0 339--352, 1970.
\newblock \doi{10.1007/BF01403177}.

\bibitem[Padmanabhan(1990)]{Padmanabhan:1989gm}
T.~Padmanabhan.
\newblock {Statistical Mechanics of Gravitating Systems}.
\newblock \emph{Phys. Rept.}, 188:\penalty0 285, 1990.
\newblock \doi{10.1016/0370-1573(90)90051-3}.

\bibitem[Bardeen(1970)]{Bardeen:1970vja}
James~M. Bardeen.
\newblock {A Variational Principle for Rotating Stars in General Relativity}.
\newblock \emph{Astrophys. J.}, 162:\penalty0 71, 1970.
\newblock \doi{10.1086/150635}.

\bibitem[Cembranos et~al.(2009)Cembranos, Olive, Peloso, and
  Uzan]{Cembranos:2009ds}
Jose A.~R. Cembranos, Keith~A. Olive, Marco Peloso, and Jean-Philippe Uzan.
\newblock {Quantum Corrections to the Cosmological Evolution of Conformally
  Coupled Fields}.
\newblock \emph{JCAP}, 07:\penalty0 025, 2009.
\newblock \doi{10.1088/1475-7516/2009/07/025}.
\newblock \href{https://arxiv.org/abs/0905.1989}{arXiv:0905.1989}.

\bibitem[Landau and Lifshitz(1980)]{Landau:1980mil}
L.~D. Landau and E.~M. Lifshitz.
\newblock \emph{{Statistical Physics, Part 1}}, volume~5 of \emph{Course of
  Theoretical Physics}.
\newblock Butterworth-Heinemann, Oxford, 1980.
\newblock ISBN 978-0-7506-3372-7.
\newblock \doi{10.1016/c2009-0-24487-4}.

\bibitem[Read et~al.(2009)Read, Lackey, Owen, and Friedman]{Read:2008iy}
Jocelyn~S. Read, Benjamin~D. Lackey, Benjamin~J. Owen, and John~L. Friedman.
\newblock {Constraints on a phenomenologically parameterized neutron-star
  equation of state}.
\newblock \emph{Phys. Rev. D}, 79:\penalty0 124032, 2009.
\newblock \doi{10.1103/PhysRevD.79.124032}.
\newblock \href{https://arxiv.org/abs/0812.2163}{arXiv:0812.2163}.

\bibitem[Douchin and Haensel(2001)]{Douchin:2001sv}
F.~Douchin and P.~Haensel.
\newblock {A unified equation of state of dense matter and neutron star
  structure}.
\newblock \emph{Astron. Astrophys.}, 380:\penalty0 151, 2001.
\newblock \doi{10.1051/0004-6361:20011402}.
\newblock
  \href{https://arxiv.org/abs/astro-ph/0111092}{arXiv:astro-ph/0111092}.

\bibitem[Pappas et~al.(2019)Pappas, Doneva, Sotiriou, Yazadjiev, and
  Kokkotas]{Pappas:2018csu}
George Pappas, Daniela~D. Doneva, Thomas~P. Sotiriou, Stoytcho~S. Yazadjiev,
  and Kostas~D. Kokkotas.
\newblock {Multipole moments and universal relations for scalarized neutron
  stars}.
\newblock \emph{Phys. Rev. D}, 99\penalty0 (10):\penalty0 104014, 2019.
\newblock \doi{10.1103/PhysRevD.99.104014}.
\newblock \href{https://arxiv.org/abs/1812.01117}{arXiv:1812.01117}.

\bibitem[Yagi and Stepniczka(2021)]{Yagi:2021loe}
Kent Yagi and Michael Stepniczka.
\newblock {Neutron stars in scalar-tensor theories: Analytic scalar charges and
  universal relations}.
\newblock \emph{Phys. Rev. D}, 104\penalty0 (4):\penalty0 044017, 2021.
\newblock \doi{10.1103/PhysRevD.104.044017}.
\newblock \href{https://arxiv.org/abs/2105.01614}{arXiv:2105.01614}.

\bibitem[Cembranos and Diaz-Gimenez(2026)]{Cembranos:2025ovr}
Jose A.~R. Cembranos and Luis Diaz-Gimenez.
\newblock {Hydrodynamical Misner{\textendash}Sharp formulation for
  gravitational collapse in scalar-tensor theories}.
\newblock \emph{Eur. Phys. J. C}, 86\penalty0 (6):\penalty0 669, 2026.
\newblock \doi{10.1140/epjc/s10052-026-15780-3}.
\newblock \href{https://arxiv.org/abs/2512.17526}{arXiv:2512.17526}.

\end{thebibliography}

\end{document}